# Canine extrahepatic portosystemic shunt attenuation modeled with one-dimensional computational fluid dynamics

Schuyler Brennan[1], Nathan C. Nelson[2], Sohee Bae[3], Mette Olufsen[1*]

1 Department of Mathematics, NC State University

2 Department of Molecular Biomedical Sciences, NC State University

3 Department of Clinical Sciences, NC State University

* Corresponding author

Email: msolufse@ncsu.edu

**Abstract** Congenital extrahepatic portosystemic shunts (EHPSS) are vascular anomalies characterized by an abnormal vessel that connects the portal and systemic venous circulations. EHPSS are most common in puppies of small, purebred dog breeds, and surgical attenuation is the treatment of choice. To improve patient-specific surgical planning for EHPSS dogs, we built a 1-dimensional computational fluid dynamics (1D CFD) model that simulates hemodynamics in the portal networks of EHPSS dogs pre- and post-surgery. We simulated two surgical treatments: instantaneous complete occlusion and gradual attenuation. Our model predicted severe portal hypertension following instantaneous complete occlusion and only a slight increase in pressure following gradual attenuation. Under the latter conditions, we coupled the 1D CFD model to a growth and remodeling (G&R) model, which simulated portal vasculature growth as blood flow was gradually redirected through the liver by assuming vessels self-regulate to maintain constant wall shear stress. Thus, this study develops the first slow-time G&R model driven by an entirely 1D CFD model. With further validation, this approach could support patient-specific surgical planning by predicting hemodynamic and vascular adaptations to different shunt attenuation strategies and potentially help assess the risk of surgical complications.

## Key Points

- Congenital extrahepatic portosystemic shunts (EHPSS) are vascular anomalies characterized by an abnormal vessel that connects the portal and systemic venous circulation, most commonly found in the puppies of small, purebred dogs.
- The treatment of choice for EHPSS is surgical attenuation, but this surgery can have adverse effects including portal hypertension.
- This paper presents a 1-dimensional computational fluid dynamics (1D CFD) model coupled with a growth and remodeling model to simulate the portal vasculature hemodynamics during surgical EHPSS closure.
- With further validation, this approach could support patient-specific surgical planning by predicting hemodynamic and vascular adaptations in response to different shunt attenuation strategies.

**Schuyler Brennan** is a Biomathematics Ph.D. student at North Carolina State University. She completed a B.S. in Quantitative Biology in December 2024 at the University of Delaware. From January to August 2025, she worked as a research assistant at Indiana University Indianapolis developing a mathematical model of ocular blood flow with applications in glaucoma. Her current research focuses on developing mathematical models to simulate cardiovascular dynamics in healthy and diseased systems.

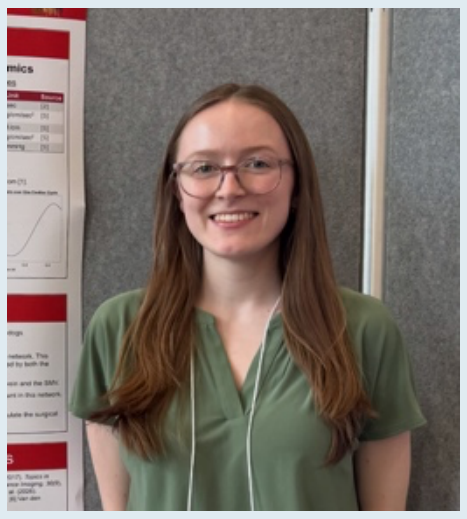

# Introduction

Congenital extrahepatic portosystemic shunts (EHPSS) are vascular anomalies characterized by a vessel that connects the portal and systemic venous circulations, allowing portal blood to bypass the liver (Watson & Herrtage, 1998; John W. Hermanson *et al.*, 2020). The liver has a unique dual blood supply from the portal vein and hepatic artery. In dogs, the portal vein provides approximately 80% of total hepatic blood flow and carries nutrient-rich blood from the abdominal digestive organs, while the hepatic artery supplies the remaining 20% (John W. Hermanson *et al.*, 2020). Consequently, diversion of portal blood through an EHPSS reduces hepatic perfusion and contributes to impaired hepatic development and function. As a result, substances normally metabolized by the liver enter the systemic circulation, resulting in a range of neurological, gastrointestinal, and urinary symptoms (Beardall *et al.*, 2023). EHPSS are most common in small, purebred dog breeds including Maltese, Yorkshire terriers, and pugs (Nelson & Nelson, 2011). Computed tomography angiography (CTA) is considered the gold-standard imaging modality for detecting and anatomically characterizing EHPSS, providing detailed visualization of shunt morphology and the portal vasculature (Kim *et al.*, 2013; Umek *et al.*, 2023; Weisse *et al.*, 2024).

Surgical attenuation is the treatment of choice for a single congenital EHPSS. Although complete ligation may be possible in some dogs, this treatment often results in life-threatening portal hypertension because the underdeveloped intrahepatic portal vasculature cannot accommodate the abrupt increase in portal blood flow (Vogt *et al.*, 1996; Beardall *et al.*, 2023). Gradual attenuation using devices such as an Ameroid ring constrictor or cellophane band allows portal blood flow to be progressively redirected through the liver, giving the intrahepatic portal vasculature time to adapt to the increased flow. However, the rate and duration of shunt attenuation vary (Sereda & Adin, 2005) .Constructing a realistic mathematical model of shunt attenuation could help enable virtual treatment planning and predict clinical outcomes that are difficult to assess before operating, such as which dogs are most likely to develop postoperative hypertension.

To predict postoperative portal hypertension and other clinical complications associated with EHPSS treatments, we developed a one-dimensional computational fluid dynamics (1D CFD) model that provides valuable insight into the hemodynamic patterns of the disease. We adapted the mathematical framework originally developed for humans (Li *et al.*, 2026) to examine hemodynamics in dogs with EHPSS. We coupled our 1D CFD model with a remodeling algorithm, devising a framework for in silico prediction of liver hemodynamics during shunt attenuation. One of the major benefits of our model is its ability to predict portal hypertension, a life-threatening complication associated with surgical shunt attenuation. The proposed framework has the potential to help surgical teams predict hemodynamic outcomes before operating. To our knowledge, this is the first mathematical model used to predict hemodynamics in canine EHPSS vascular networks and to investigate the effects of gradual shunt attenuation treatments. While developed for dogs, this framework has the potential for translational applications in human health. For example, atherosclerosis is characterized by gradual vessel narrowing as the disease progresses and simultaneous vascular bed remodeling as the arterial walls stiffen (Sutton-Tyrrell *et al.*, 2002; Writing Group Members *et al.*, 2008; Hayashi *et al.*, 2010). Broadly, this framework is appropriate for studying the effects of gradual vessel narrowing on downstream hemodynamics and vascular geometry.

Several previous computational studies have examined hemodynamics in human livers. For example, George *et al.* (2015) employed a 3-dimensional computational fluid dynamics (3D CFD) model to predict patient-specific blood velocity and distribution to each liver lobe in healthy and cirrhotic patients. This model is physiologically realistic, but computationally expensive; as a result, predictions were made in a small number of vessels rather than the entire organ-spanning network. Lin *et al.* (2021) also developed a 3D CFD model for hepatic blood flow using parallel computing to reduce computational time. Their model required five-hour runtime on a parallel computer with 1000 processor cores to predict 3D hemodynamics in the entire liver-spanning vascular network. While this is a significant improvement over previous 3D CFD models, it is still unrealistic for clinical applications, where the computational resources needed to achieve this runtime may not be available. To decrease model runtime, some researchers reduce model complexity by using a 1D CFD model. For example, Li *et al.* (2026) predicted blood pressure and perfusion in virtual patients with Fontan-associated liver disease. 1D CFD models can capture patient-specific network attributes while remaining computationally inexpensive, which often makes them preferred for studying disease in clinical settings. For this reason, we developed a 1D CFD model to study canine EHPSS.

Our first objective was to simulate patient-specific hemodynamics in EHPSS portal networks, and our second objective was to couple slow-time shunt attenuation over several weeks following surgery to short-time hemodynamics predictions over a few cardiac cycles. Most existing 1D CFD models make periodic predictions on a static vascular network. This means that the geometric characteristics of the network, such as vessel length and reference diameter, remain constant over the course of the simulation (Formaggia *et al.*, 2003; Kachabi *et al.*, 2024; Blanco & Müller, 2025; Li *et al.*, 2026). However, this is insufficient for modeling EHPSS attenuation, as the network vessels must grow to accommodate increased flow to the liver as the shunt attenuates. One study by Yuhn *et al.* (2019) developed a 1D CFD model for celiac artery stenosis that predicts vascular remodeling after imposing 10, 20, 30, 40, 50, 60, 70, 80, 90, or 100% stenosis in an arterial network. Their model assumes that after stenosis is imposed, all other vessels in the network self-regulate by adjusting their diameter to maintain a constant wall shear stress (WSS), a well-documented mechanism of vascular adaptation (Pries *et al.*, 1998; Alarcon *et al.*, 2006; Humphrey, 2008). Although originally developed to describe arterial self-regulation, in which arteries sense changes in WSS and actively constrict or relax arterial smooth muscle to control diameter, we apply this method to our venous network. Veins can passively increase or decrease diameter in response to changes in blood flow (Vanhoutte, 1987; Tansey *et al.*, 2019). Because WSS is directly proportional to blood flow, we use it as a proxy for blood flow to predict how the venous diameters will change as blood flow is gradually redirected through the liver.

Blood redistribution to the liver occurs gradually because the EHPSS attenuates slowly following surgery. However, the vascular remodeling suggested by Yuhn et al. (2019) captures only changes following an instantaneous imposition of a fixed degree of stenosis (e.g., 20% reduction in vessel diameter). While 3D models that capture the interplay between imposed mechanical insult and hemodynamics on a longer timescale exist (Wu & Shadden, 2015), these studies are limited to a few vessels due to their computational expense. To address this, we expand the standard 1D CFD model by adding a time-dependent shunt attenuation model, enabling us to predict network adaptation on a slow timescale.

To create a virtual veterinary surgical planning tool, this study simulates hemodynamics in a healthy and an EHPSS network extracted from CTA images of small-breed dogs. From the images, we construct vascular networks and compare blood flow and pressure waveforms in both networks using numerical solutions from our 1D CFD model. These solutions allow us to quantify the hemodynamic implications of shunt severity by predicting how much of the total blood flow is diverted from the liver. We investigate the impact of two shunt attenuation methods on the downstream, liver-spanning network hemodynamics and geometry. We predict how blood flow distribution through the network changes as the shunt closes and how these hemodynamic changes drive vascular growth and remodeling. Finally, we reconstruct 3D renderings of the predicted postoperative vasculature to visualize network growth.

# Methods

The framework presented in this study was used to predict patient-specific hemodynamics in dogs with extrahepatic portosystemic shunts (EHPSS). Computed tomography angiography (CTA) images were segmented, and centerlines were generated along each vessel; these were converted into a directed graph. A one-dimensional computational fluid dynamics (1D CFD) model was solved in the image-derived network. EHPSS treatment was modeled by imposing a mechanical insult to the network, driving hemodynamic changes in response to shunt remodeling.

## Ethical approval

CTA images from the two canine patients were selected from archival data available at the NC State College of Veterinary Medicine. Hemodynamic data were extracted from previously published studies (Abou-Arab *et al.*, 2022). All results reported were obtained using computational techniques.

## Data

This study used CTA images downloaded from the NC State College of Veterinary Medicine archives. The selected canine patients included a 9-month-old, 4.9 kg healthy Yorkipoo and a 16-month-old, 2.15 kg Yorkshire terrier with a left-gastric phrenic EHPSS, one of the most common shunt morphologies (Nelson & Nelson, 2011). The CTA technique employed multiple post-contrast acquisitions to capture arterial, venous, and delayed phases of circulation. The vasculature segmentations generated in this study used the venous-phase images, which provided the clearest depiction of the portal vasculature. Portal vein hemodynamic data were obtained by digitizing, scaling, and smoothing a portal vein flow waveform from a human study (Abou-Arab *et al.*, 2022) to be appropriate for small dogs (Fig. 1a) (Sartor *et al.*, 2010). The length-to-radius ratio of the liver-spanning vasculature was estimated using the vessels visible in the CTA images. Other parameters describing blood and blood vessel physical properties, network geometry, and cardiac cycle length were estimated from the literature (Table 1).

## Image Segmentation & Graph Generation

Three steps were employed to generate patient-specific vascular networks for fluid dynamics simulations: (i) constructing 3D renderings of the vasculature, (ii) extracting centerlines (via skeletonization), and (iii) converting the skeleton into a directed graph that stores vessel connectivity and radii.

**(i) 3D rendering:** To generate the 3D renderings, CTA images stored as DICOM files were imported into 3D Slicer (Fedorov *et al.*, 2012), an open-source segmentation software. 3D volume renderings of the canine liver, extrahepatic shunt, and portal and hepatic vein networks were extracted from the images (Fig. 2). Renderings were initially generated using the automatic grow-from-seeds function of 3D Slicer, and manually refined using the paint, erase, scissors, islands, and smoothing tools. The liver organ renderings were used to calculate liver volume with the Segment Statistics module of 3D Slicer. The final portal network renderings were saved as Nearly Raw Raster Data (NRRD) files, which are commonly used for 3D medical images.

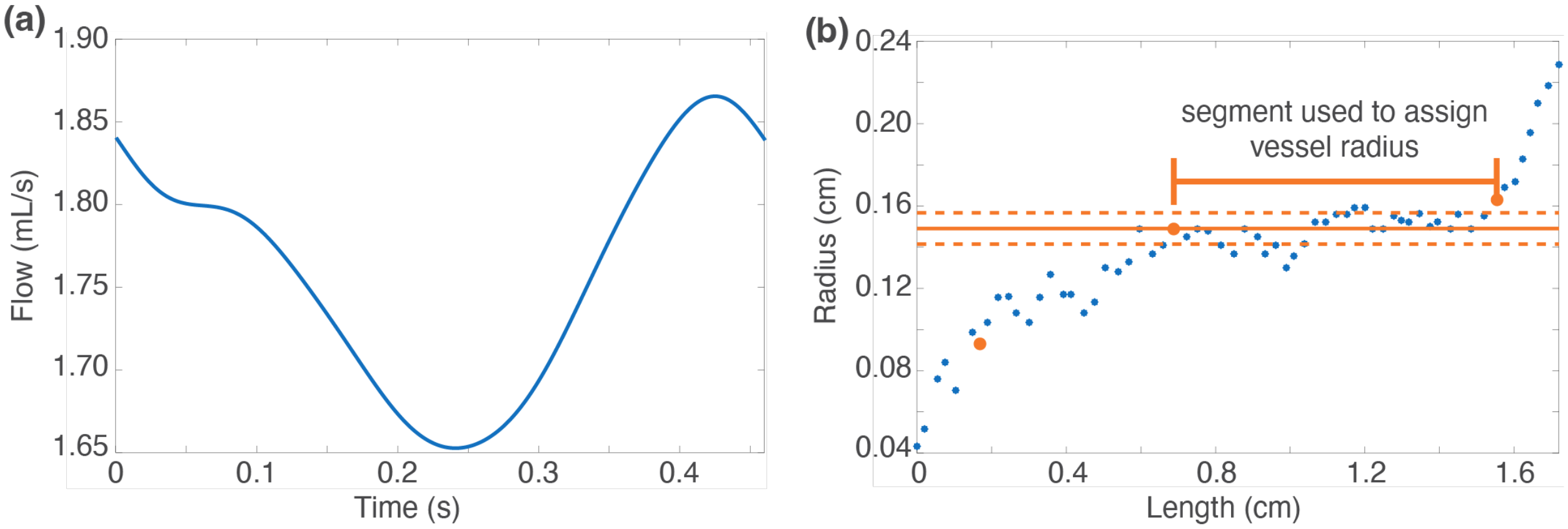

**Figure 1. Inflow and vessel radii**. (a) Inflow waveform. (b) Radius plotted along the vessel length. Orange circles indicate change points. The solid orange line indicates the mean radius along the segment used to assign the vessel radius. Dashed orange lines indicate the standard deviation from the mean over the segment used to assign the radius.

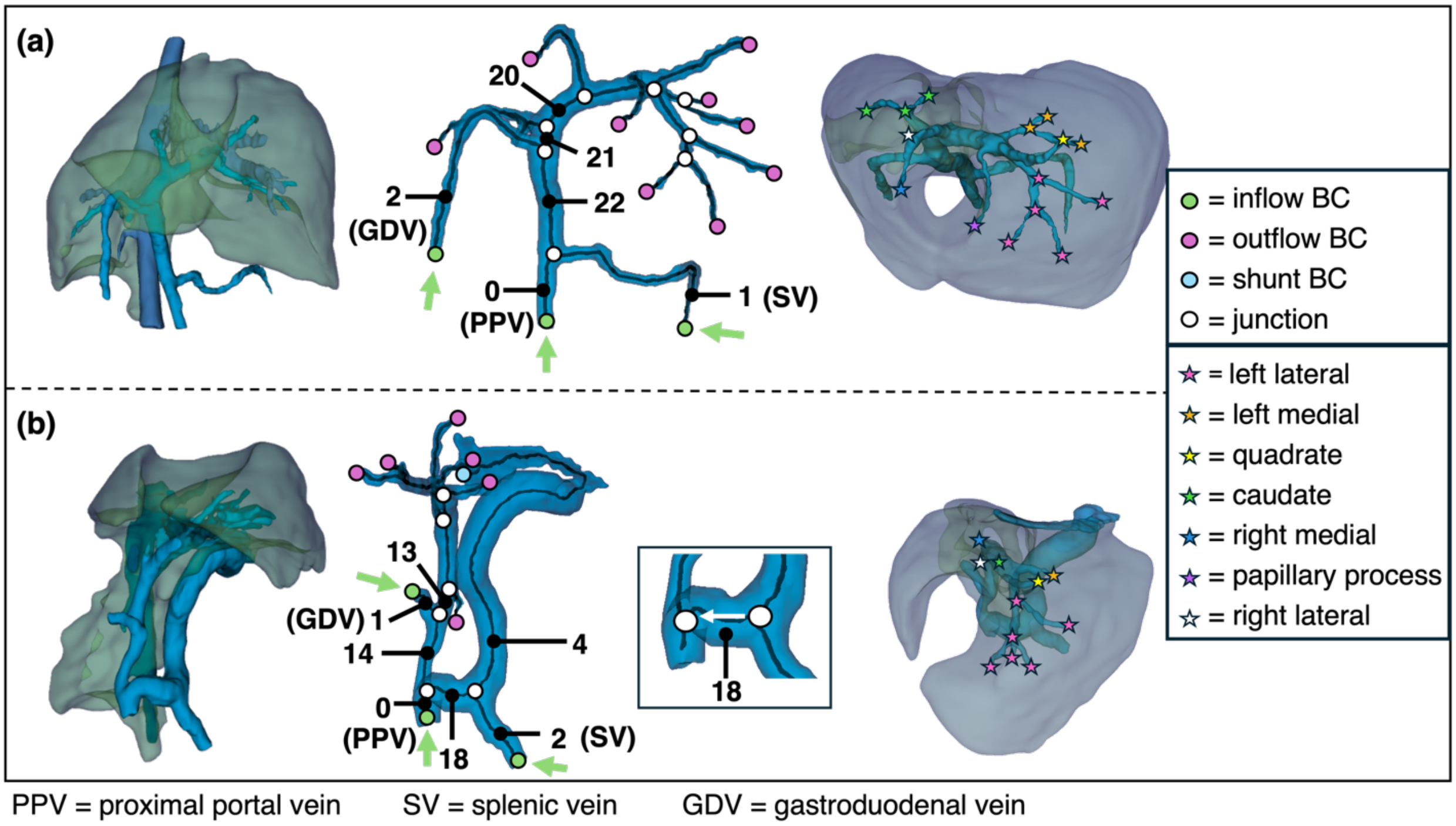

**Figure 2. 3-dimensional renderings of the liver and its vasculature.** 3D rendering of healthy dog liver (green), portal network (light blue), and hepatic vein network (dark blue). The portal network has labeled vessels, junctions, and boundaries. The vessels are also labeled by their location (lobe). (b) 3D rendering of EHPSS dog liver, portal network, and hepatic vein network. The orientation of vessel 18 within the directed network is also shown.

**(ii) Skeletonization:** Centerlines of the portal networks were determined using skeletonization, performed by passing the NRRD files into the Spatial Graph Extractor (SGExt) software (Hernandez-Cerdan, 2023). This process involved two steps: (a) Creation of a distance map by labeling each voxel of the rendered image by its nearest distance to the background (Chambers *et al.*, 2020). (b) Generation of a centered “skeleton”, obtained by iteratively removing voxels. The distance map was used to ensure that the skeleton was centered within each vessel.

**(iii) Graph generation:** SGExt converted each centerline voxel to a node and connected them with edges to form a graph, which was saved as a .dot file. SGExt also identified a larger-scale graph in which the edges were blood vessels, and the nodes were vessel junctions. The junction nodes of the blood vessel graph were identified from the small-scale graph as nodes with degree >2. The degree-2 nodes from the small-scale graph were connected to form the blood vessels. SGExt also identified terminal end points as nodes with degree 1. SGExt outputted node coordinates in Euclidean space, a labeled graph with nodes and connecting edges, and the radius at each voxel along the length of each vessel. Note that the graph generated by SGExt did not orient vessels or label terminal nodes as “input” or “output”.

The graph generated by SGExt was processed using in-house MATLAB code to form a directed graph as detailed by Chambers et al. (2020) and Bartolo et al. (2024). These scripts cleaned the network by removing false (short) branches, double edges, duplicate points, and small cycles (Chambers *et al.*, 2020). The network processing also enabled users to remove erroneously generated vessels (typically artifacts from the 3D rendering), identify the root vessel(s), and generate trifurcations at vessel junctions. Furthermore, these scripts assigned vessel orientation within the network, converting it into a directed graph. The algorithm developed by Bartolo et al. (2024) identified the radius along each vessel. This was done by examining the recorded radius at each centerline voxel. The Bartolo algorithm used change points, or loci along the vessel where the radius behavior changed, to identify the characteristic shape of each vessel (Fig. 1b). These change points were used to divide the vessel into segments. The mean vessel radius and its variance were determined from the segment that best represented the true vessel radius (Fig. 1b). For most vessels, this is the segment with the smallest slope.

The network processing algorithms were updated to allow for multiple inflow vessels within a single network. In EHPSS networks, the shunt often originates upstream of the true portal vein, branching from the gastroduodenal or splenic veins. To maintain consistency while ensuring that the entire shunt was captured, each segmentation included three inflow vessels: the proximal portal vein (PPV), the splenic vein (SV), and the gastroduodenal vein (GDV). We defined the PPV as the confluence of the cranial and caudal mesenteric veins. The first vessel that received merged flow from all three sources was the true portal vein. The algorithm used to orient the directed graph was designed such that all three inflow vessels flowed into the organ network, all interior vessels flowed towards the liver, and the shunt flowed away from the liver (Fig. 2).

The directed graph of vessels and junctions was stored as a connectivity matrix representing the portal network. Each vessel was labeled with its length, radius, orientation, and the vessels it connected to. In summary, the 3D volume renderings were converted to a 1D directed graph while maintaining patient-specific properties. Although the true geometry existed in three dimensions, fluid-dynamic predictions were made only in one-dimensional space. However, these one-dimensional predictions could be projected back onto the 3-dimensional domain to predict hemodynamics throughout the liver organ.

## One-dimensional fluid dynamics

Hemodynamics in the previously described geometry were predicted using a 1D CFD model derived from the Navier-Stokes equations. The model related pressure $p(x,t)$ (mmHg), blood flow $q(x,t)$ (mL/s), and cross-sectional vessel area $A(x,t)$ ($cm^2$) over a single cardiac cycle of length T (s). We solved the 1D CFD model in each vessel using the two-step Lax-Wendroff-Richtmyer explicit finite-difference scheme. We assumed that each vessel was represented by a straight compliant tube of constant length, that blood in the large vessels was incompressible (constant density $\rho$, g/mL), that the flow was Newtonian and viscous, and that blood flow was axisymmetric about the centerline and swirl-free. Under these assumptions, the 1D Navier-Stokes equations for conservation of mass and balance of momentum were

$$\frac{\partial q}{\partial x} + \frac{\partial A}{\partial t} = 0 \tag{1}$$

$$\frac{\partial q}{\partial t} + \frac{4}{3}\frac{\partial}{\partial x}\left(\frac{q^2}{A}\right) + \frac{A}{\rho}\frac{\partial p}{\partial x} = -\frac{8\pi\nu q}{A} \tag{2}$$

where $t$ (s) denoted time, $x$ (cm) the axial position along the vessel, and $\nu = \mu/\rho$ ($cm^2/s$) the kinematic viscosity. $\mu$ (g/cm/s) was the fluid viscosity. Equations (1) and (2) were derived assuming fully developed flow, i.e., the velocity profile in the portal vasculature was assumed parabolic. The axial velocity, $u_x(r, x, t)$ (cm/s), was defined as

$$u_x(r, x, t) = 2\overline{u}_x(x, t) \left(1 - \frac{r^2}{R^2}\right), \qquad 0 \leq r \leq R \tag{3}$$

where $\overline{u}_x(x, t)$ (cm/s) was the axial velocity at the center of the vessel and $R = \sqrt{A}/\pi$ (cm) was the vessel radius.

The system was closed with a pressure-area relation derived from a linear stress-strain relation (Qureshi *et al.*, 2019), as

$$p(x, t) - p_0 = \frac{4}{3} \frac{Eh}{r_0(x)} \left(\sqrt{\frac{A_0(x, t)}{A(x, t)}} - 1\right), \qquad \frac{Eh}{r_0(x)} = k_1 e^{k_2 r_0(x)} + k_3, \tag{4}$$

where $r_0(x)$ (cm) was the reference radius, which was obtained from the 3D images. $p_0$ (mmHg) was the reference pressure, i.e., the pressure at which the vessel achieved its reference radius $r_0(x)$ . Assuming that the reference pressure equals the ambient pressure, this could also be interpreted as the external pressure on the vessel. $E$ ($g/cm/s^2$) was Young’s modulus, $h$ (cm) the vessel wall thickness, and $k_1$ ($g/cm/s^2$), $k_2$ (1/cm), and $k_3$ ($g/cm/s^2$) wall-stiffness parameters.

The Navier-Stokes equations were solved numerically to periodic convergence using the two-step Lax-Wendroff method. The solution saved over a cardiac cycle represents the short timescale. Details of the numerical method can be found in Olufsen *et al.* (2000). The system of equations (1) and (2) was hyperbolic with characteristics pointing in opposite directions. As a result, one boundary condition was needed at the inlet and outlet of each vessel. This assumption led to three types of boundary conditions applied at the inlet, junctions, and outlets.

At each inlet, we prescribed a periodic inflow waveform (Fig. 1a) discretized into the number of time-steps required by the numerical solver. Since the model had three distinct inlets, the total flow to the system was distributed proportionally to the cross-sectional area of each inlet vessel as

$$q_j(0, t) = \frac{A_j}{\sum_{n=0}^{2} A_j} q_{ref}(t), \tag{5}$$

where $q_{ref}$ denoted the total volumetric flow generated by the inflow waveform and $A_j, j = 0, 1, 2,$ represented the cross-sectional area of each of the three inflow vessels.

At each junction, we imposed conservation of mass and pressure continuity (Olufsen, 1999; Olufsen *et al.*, 2000) as

$$q_p(L, t) = \sum_i q_{d_i} \quad \text{and} \quad p_p(L, t) = p_{d_i}. \tag{6}$$

Index $p$ represented the parent vessel, and indices $d_i$ represented the $i$ daughter vessels. The networks analyzed in this study contained vessel bifurcations and trifurcations; i.e., each parent had either two or three daughter vessels.

The outflow conditions for this model were mixed. For the intrahepatic terminal veins, a structured tree was generated at the terminus of each vessel to represent the small downstream vessels within the liver. The structured tree bifurcated asymmetrically in a self-similar manner. The daughter vessel radii were scaled to the parent radius by factors $\alpha$ and $\beta$ such that $r_{d1} = \alpha r_p,\ r_{d2} = \beta r_p,\ \alpha > \beta$. Each vessel’s length was scaled relative to its radius by a length-to-radius factor $l_{rr}$ ($l_i = l_{rr} r_i$). The structured tree bifurcated until the radii of every vessel was smaller than a prescribed minimum radius $r_{min}$. In this tree, linearized 1D CFD equations were solved semi-analytically in the frequency domain to generate the impedance at the root of the tree, defined as $Z(x, \omega) = P(x, \omega)/Q(x, \omega)$ (Olufsen, 1999). The impedance was determined at the beginning of each vessel (at $x = 0$) as a function of the impedance at the end of the same vessel (at $x = L$) as

$$Z(0, \omega) = \frac{i g_\omega^{-1} \sin\left(\frac{\omega L}{c}\right) + Z(L, \omega) \cos\left(\frac{\omega L}{c}\right)}{\cos\left(\frac{\omega L}{c}\right) + i g_\omega Z(L, \omega) \sin\left(\frac{\omega L}{c}\right)}, \qquad \omega \neq 0 \tag{7}$$

$$Z(0,0) = \frac{8 \mu l_{rr}}{\pi r_0^3} + Z(L, \omega), \qquad \omega = 0 \tag{8}$$

where $g_\omega = \sqrt{C A_0 (1 - F_J)/\rho}$ and $c = \sqrt{A_0 (1 - F_J)/\rho C}$. In this equation, $C = \frac{\partial A}{\partial p} = \frac{3 A_0 r_0}{2Eh}$ denoted the vessel compliance and $F_J$ was a ratio of Bessel functions. The root impedance was obtained using a recursive algorithm that propagated the vessel impedance over the junctions, using the same junction conditions (Equation (6)) imposed in the large vessels. In the frequency domain, the junction conditions were given by

$$\frac{1}{Z_p} = \frac{1}{Z_{d_1}} + \frac{1}{Z_{d_2}}. \tag{9}$$

The impedance predicted at the large vessel terminals served as the outflow boundary condition. Details of the calculation were presented in Olufsen (1999, 2000).

For the shunt, which was also a terminal vessel of the portal system, a constant outlet pressure of 5 mmHg was prescribed as the outlet boundary (Buob *et al.*, 2011; Qureshi, 2013). Unlike the terminal vessels within the liver, the shunt did not branch into a vascular bed. Instead, it emptied directly into the vena cava, a large vein that returns blood to the heart. Therefore, a constant pressure was prescribed at the shunt terminus to represent the vena cava.

## Wall shear stress

Wall shear stress (WSS), the tangential stress exerted by the fluid on the vessel wall, was denoted by $\tau$ ($g/cm/s^2$). Because we assumed that blood was Newtonian with a parabolic velocity profile, WSS could be calculated using the differential equation

$$\tau = -\mu \frac{\partial u}{\partial r} = \frac{4 \mu q}{\pi R^3} \tag{10}$$

evaluated at the edge of the vessel, where the lumen met the vessel wall, i.e., at $r = R$ (Li *et al.*, 2026).

We used time-averaged wall shear stress (TAWSS) to capture flow behavior over the entire cardiac cycle in each vessel (Yuhn *et al.*, 2019). The absolute value of flow was used in the TAWSS calculation to measure the blood flow through the vessel without capturing the flow direction. TAWSS was denoted as $\tau_w$ (g/cm/s$^2$) and was calculated at the midpoint of the vessel’s length by averaging Equation (10) over a single cardiac cycle.

$$\tau_w = \frac{1}{T} = \int_a^b \frac{4\mu|Q|}{\pi R^3} \, dt \tag{11}$$

## Shunt closure

The shunt radius, $S$, defined in Equation (12) as a function of $t_n$ (hours), denoted the long-time scale, the weeks over which the shunt attenuated. Surgical EHPSS treatment with a constrictor device was simulated by imposing linear shunt attenuation, the simplest assumption, defined by

$$S(t_n) = \left(-\frac{1}{T_S} t_n + 1\right) S_0, \tag{12}$$

where $t_n = 0, 1, \ldots T_s$ (hr) refers to the number of hours since the constrictor device was surgically placed around the shunt. We chose $T_s = 672$ hours (4 weeks), which falls within a physiologically reasonable range for complete shunt occlusion (Vogt *et al.*, 1996; Sereda & Adin, 2005). In future studies, the closure timescale may be varied to represent a wider range of surgical outcomes. At time $t_n = 0$, the moment of simulated constrictor device placement, the shunt had radius $S_0$, the original radius extracted from the CTA images, shown in Fig. 2. We assumed that the shunt radius decreased linearly until time $t_n = T_S$, when the shunt had radius zero. Thus, $T_S$ represented the time of complete shunt occlusion.

## Postoperative portal vein network growth

As shunt attenuation was imposed and blood flow was redirected to the liver, the portal vein network was simultaneously allowed to grow in response to the increased hepatic blood supply. This network growth model was examined at two distinct timescales: a long timescale, denoted by $t_n$, where vessel growth within the liver was predicted on a timescale of hours, $0 < t_n < 672$ (4 weeks), and a short timescale where hemodynamic predictions were made by solving the 1D CFD over one cardiac cycle on a timescale of seconds, $0 < t_i < T$. Our 1D CFD model was solved over several cardiac cycles at each hour, denoted by the subscript $i$, predicting $q(x,t)$, $p(x,t)$, $A(x,t)$, and TAWSS as the vasculature grew, and then was solved once to convergence at each hour $t_n$. We assumed that when simulating shunt closure over several weeks, incrementing time by an hour created a sufficiently well-resolved numerical grid to capture all meaningful changes in network dimensions. Because we were calculating periodic steady-state solutions, we assumed no meaningful changes in hemodynamics between shunt diameter updates. We could therefore take steps on the long timescale once a steady state had been reached for each hour.

Vessel diameters were updated each hour to maintain homeostatic WSS, allowing the portal network veins to passively constrict or dilate in response to changes in blood flow. Each vessel’s diameter, except the shunt diameter, was updated using Yuhn et al.’s (2019) equation

$$D_{i+1} = \left(1 + \gamma \frac{\tau_{w,i} - \tau_h}{\tau_h}\right) D_i \, , \tag{13}$$

where $\tau_h$ was the homeostatic TAWSS, defined as the TAWSS for each vessel at its original dimensions, and $\tau_{w,i}$ was the TAWSS for the vessel at iteration $i$. $\gamma$ was a nondimensional relaxation coefficient (Yuhn *et al.*, 2019). $D_i$ denotes the current diameter of a given vessel, and it was used to update network geometry, i.e., $r_0 = D_i/2$. $D_{i+1}$ was the predicted vessel diameter at the next cardiac cycle. The iteration number, $i$, represented the shorter time scale of the model, with each increment in $i$ indicating a new cardiac cycle (Fig. 3 and Algorithm 1).

**Algorithm 1** Network growth algorithm

Calculate $Q, A, p, \tau_h$<br>
i = 0<br>
**while** $t_n < T_s$ **do**<br>
 Calculate $Q, A, p, \tau_w$<br>
 **if** $0.97\tau_h < \tau_w < 1.03\tau_h$ for all vessels **then**<br>
  $t_n ++$ ▷ Step to next hour<br>
  $S(t_n) = \left(-\frac{1}{T_s}t_n + 1\right) S_0$ ▷ Decrease shunt radius<br>
  i = 0 ▷ Reset cardiac cycle count<br>
 **else**<br>
  $D_{i+1} = \left(1 + \gamma\frac{\tau_w - \tau_h}{\tau_h}\right) D_i$ ▷ Update vessel diameters<br>
  $i ++$ ▷ Step to next cardiac cycle<br>
 **end if**<br>
**end while**<br>
Calculate final $Q, A, p, \tau_w$

**Algorithm 1. Growth and remodeling**. Coupling algorithm for the short- and long-time scales of the network growth model using the diameter update Equation (13).

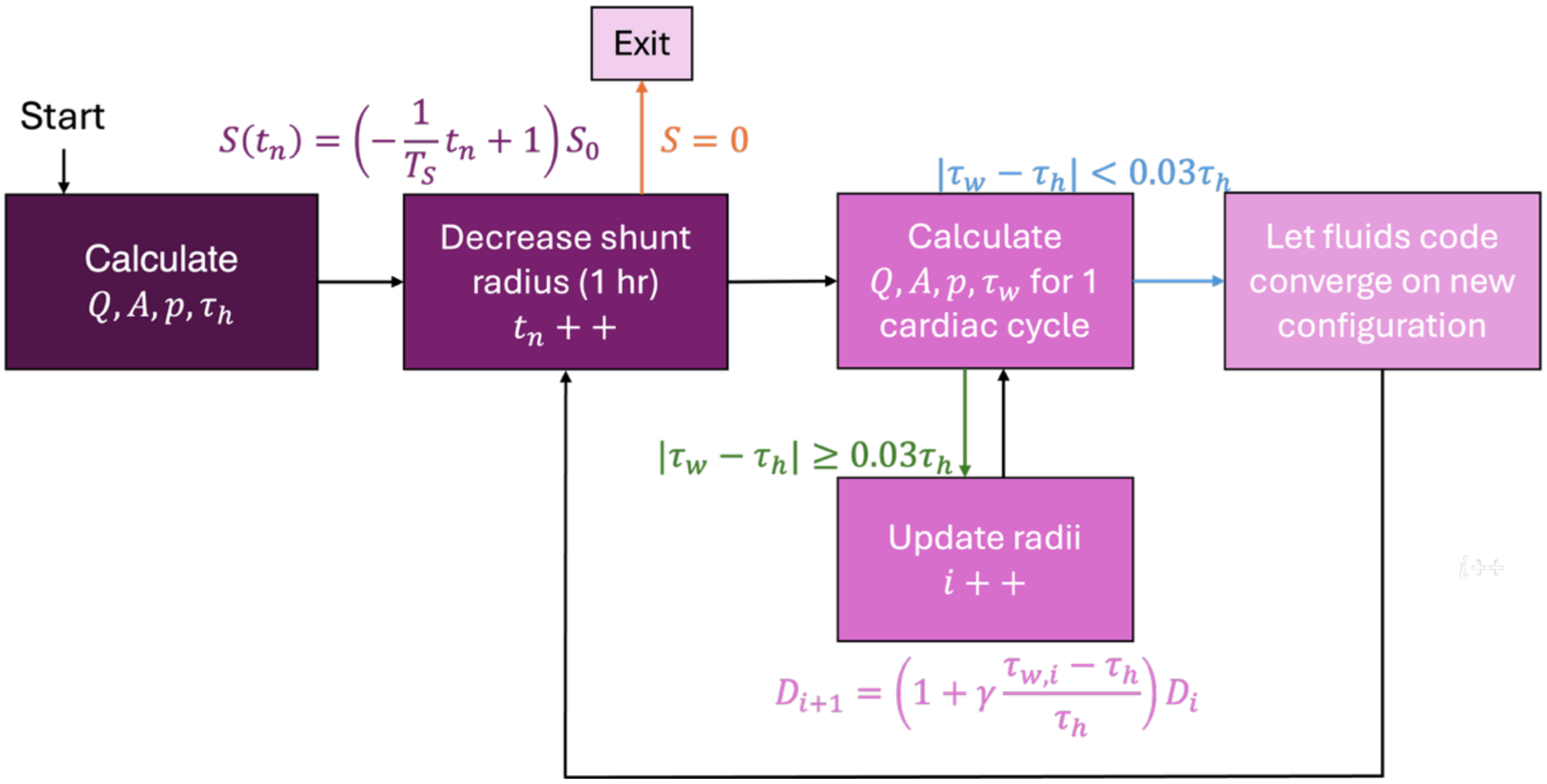

**Figure 3. Modeling workflow.** The diagram illustrates the short- and long-time-scale coupling of the 1D CFD simulations with network growth and remodeling. Hemodynamic variables include blood flow $q(x,t)$, cross-sectional blood vessel area $A(x,t)$, pressure $p(x,t)$, homeostatic TAWSS $\tau_h$, current TAWSS $\tau_w$, and diameter $D$. Hemodynamic parameters include the original shunt radius $S_0$, the time it takes the shunt to fully close $T_S$, and a relaxation coefficient $\gamma$. The timescales are denoted by $t_n$ and $t_i$. $t_n$ denotes the number of hours since the constrictor device was placed, and $t_n$++ represents taking a step in the long timescale. $t_i$ $(0 < t_i < T, i = 0, 1, 2, \ldots)$ represents the short timescale on which the 1D CFD model is solved, where $i$ is a subscript that counts the number of cardiac cycles simulated at each hour. $i$++ represents simulating a new cardiac cycle without taking a step in the long timescale.

Algorithm 1 and Fig. 3 detail the long- and short-timescale coupling used to simulate shunt closure and simultaneous portal network growth. First, we predicted hemodynamics in the original EHPSS network configuration (line 1). To simulate shunt attenuation, we took a step on the long timescale (line 6), which incremented time by one hour. At this time, the shunt radius was decreased using Equation (12) (line 7). Then, hemodynamics were predicted in the new configuration, and TAWSS was recalculated for each vessel in the network (line 4). If the TAWSS of any vessel deviated by more than 3% from its homeostatic value, i.e., if $|\tau_w - \tau_h| \geq 0.03\tau_h$ (line 9), the diameter of each vessel in the network was updated using Equation (13) (line 10) and hemodynamics were recalculated (line 4). This process was repeated until all vessels had a TAWSS within 3% of their homeostatic TAWSS (line 5). For each hour, the 1D fluid dynamics model was solved to periodic steady state on the new geometric configuration. Next, another long time step was taken (line 6), and the shunt diameter decreased again (line 7). This process was repeated until the shunt was completely attenuated (line 3).

Two exceptions to the TAWSS conversion criteria were made. One was for the shunt, which we assumed would only change diameter in response to the constrictor device; i.e., this vessel did not self-regulate to maintain constant TAWSS. The other was for vessels undergoing flow reversal. This exception was made because blood velocity, and thus blood flow, could become nearly stagnant when the flow reversed. Using Equation (13) to update the diameter caused the vessel area to drop to zero, which led to numerical instability. By continuing to update the vessel’s diameter without forcing the vessel’s TAWSS to converge, the vessel was still allowed to constrict, but it did not collapse. This exception had a negligible impact on the vessel’s diameter up to the moment of reversal.

## Model parameters

**Table 1. Global parameter values.**

| Parameter | Notation | Value | Unit | Source |
| --- | --- | --- | --- | --- |
| Cardiac cycle period | $T$ | 0.46 | s | Cruz Aleixo et al. 2017 |
| Blood density | $\rho$ | 1.074 | g/cm^3 | Baik 2002 |
| Blood viscosity | $\mu$ | 0.039 | g/cm/s | Baik 2002 |
| Reference pressure | $p_0$ | 7.7 | mmHg | Li et al. 2026 |
| Structured tree parameters | $\alpha, \beta$ | 0.9, 0.6 | | Li et al. 2026 |
| Minimum structured tree radius | $r_{min}$ | 0.01 | cm | Li et al. 2026 |
| Large vessel stiffness | $k_1$ | 2e+6 | g/cm/s^2 | Li et al. 2026 |
| Large vessel stiffness | $k_2$ | 25 | 1/cm | Li et al. 2026 |
| Large vessel stiffness | $k_3$ | 3e+5 | g/cm/s^2 | Li et al. 2026 |
| Small vessel stiffness | $ks_1$ | 2e+6 | g/cm/s^2 | Li et al. 2026 |
| Small vessel stiffness | $ks_2$ | 35 | 1/cm | Li et al. 2026 |
| Small vessel stiffness | $ks_3$ | 2e+5 | g/cm/s^2 | Li et al. 2026 |
| Relaxation coefficient | $\gamma$ | 0.1 | | Yuhn et al. 2019 |
| Length-to-radius ratio | $l_{rr}$ | 24 | | Calculated |

Table 1 lists geometric and hemodynamic parameters. Geometric parameters included specification of the length, radius, and connectivity of the large vessels and the scaling parameters specifying the structured tree (small vessels). Large vessel geometry parameters were generated from the CTA images as described in the data section. Structured tree parameters included scaling parameters $\alpha$ and $\beta$, minimum vessel radius $r_{min}$, and length to radius ratio $l_{rr}$. $\alpha, \beta$, and $r_{min}$ were inferred from literature (Li *et al.*, 2026), while $l_{rr}$ was estimated using all available vessel dimensions (mean radii and lengths) extracted from the CTAs.

Hemodynamic parameters included cardiac cycle length $T$ (sec), ambient pressure $p_0$ (mmHg), blood viscosity $\mu$ (g/cm/sec), blood density $\rho$ ($g/cm^3$), and stiffness parameters $k_1^{\boldsymbol{i}}, k_2^{\boldsymbol{i}}, k_3^i, i = l, s$, which specify the stiffness of the large and small vessels as in Equation (4). Here, the superscripts $l$ and $s$ denote the parameters for the large and small vessels, respectively. The cardiac cycle length was estimated using the average heart rate for small dogs (Cruz Aleixo *et al.*, 2017). Blood density and viscosity values were set to 0.074 ($g/cm^3$) and 0.039 (g/cm/s), representative of dog physiology (Baik, Seung Jin, 2002).

## Numerical simulations

Hemodynamics were simulated in two dogs: a healthy dog and an EHPSS dog. The healthy dog’s reference geometry, including $r_0$ and $A_0$, was assumed to remain constant over time. We predicted hemodynamics in this static reference geometry over a single cardiac cycle. To simulate hemodynamics in the EHPSS dog, we used a network geometry extracted from a dog with a diagnosed left gastric phrenic EHPSS. The EHPSS reference geometry was dynamic, with shunt attenuation driving network growth. We assumed it took four weeks for the shunt to fully ligate (Vogt *et al.*, 1996; Sereda & Adin, 2005). We saved snapshots of hemodynamic calculations for the EHPSS network at 0, 1, 2, 3, and 4 weeks after constrictor device placement to evaluate how hemodynamics throughout the network changed over time. After four weeks, the EHPSS network reference geometry was assumed to have reached its final configuration and remained constant.

The total blood flow to the system was held constant between the healthy and EHPSS networks, which allowed comparison of blood flow distribution between the two networks. To compare vessel size between healthy and EHPSS networks, we used the portal vein-to-aorta ratio (Pv:Ao), a common standard in veterinary literature that allowed normalized comparisons between patients. For the EHPSS networks, we assigned a terminus shunt pressure of 5 mmHg to represent the vena cava (Buob *et al.*, 2011). The healthy network did not require a constant pressure boundary condition.

# Results

The 3D renderings of the healthy and EHPSS networks are shown in Fig. 2. Both networks have three inflow vessels: the proximal portal vein (PPV), the splenic vein (SV), and the gastroduodenal vein (GDV) (vessels 0, 1, and 2). The inflow vessels are shorter in the EHPSS dog than the healthy dog (Table 2). This occurs because the inflow vessels were truncated immediately following the confluence that formed them during segmentation. Detailed descriptions of the network dimensions, including vessel lengths, radii, and labels, are listed in Table 2. The primary difference in vessel connectivity between the two dogs is the shunt (Vessel 4), which is absent in the healthy dog. The distal portion of the shunt appears flattened (Fig. 2b), likely due to compression from caudal displacement of the diaphragm during positive-pressure ventilation while the dog was under anesthesia during the CTA imaging. For simplicity, this flattened part of the shunt was not included in the shunt radius assignment. Aside from the shunt, the vessel branching patterns between the two dogs were similar, with each dog having at least one vessel traveling towards each of the six liver lobes: the left lateral, left medial, quadrate, right medial, right lateral, and caudate lobes (John W. Hermanson *et al.*, 2020). The vessels are labeled by their location, or the lobe they lie within, in Fig. 2.

The equation proposed by Kennedy et al. (2025) relates aortic diameter to dog weight and estimates that the aorta should be 0.473 cm for the healthy dog and 0.355 cm for the EHPSS dog. Aortic values extracted from the CTA images yield an aorta radius of 0.385 cm for the healthy dog and 0.26 for the EHPSS dog. Using the portal vein radii from Table 2, the portal vein-to-aorta ratio (Pv:Ao) is 0.7013 for the healthy dog and 0.46 for the EHPSS dog. The healthy Pv:Ao range for dogs is 0.7-1.25 (Umek *et al.*, 2023). This places the healthy dog in this study within the healthy Pv:Ao range and the EHPSS dog well below it, as expected in EHPSS dogs (d’Anjou, 2007; Sakamoto *et al.*, 2017; Umek *et al.*, 2023). After simulated treatment, the predicted postoperative network has a Pv:Ao ratio of 0.88, which falls within the healthy range.

In Fig. 4, we compare two groups of vessels: lobe-feeding and terminal vessels. As previously stated, the primary vessel feeding each of the six liver lobes can be identified in both dogs, which enables us to compare matched vessels. The terminal vessels represent the downstream liver-spanning network and have a similar branch order in both dogs when the portal vein is assigned generation 0. The CTA images for the two dogs were acquired at the same resolution; fewer vessels are visible in the EHPSS portal network. The healthy dog segmentation contains 24 total vessels, 19 within the liver, downstream from the portal vein. Eleven of these vessels are terminal. Four of the terminal vessels are veins that feed one of the six liver lobes (Fig. 2). This leaves 7 terminal downstream vessels (vessels 3, 4, 6, 8, 9, 10, and 12) that span the caudate, left medial, and left lateral lobes. These 7 vessels have an average length of 1.56 cm, and their radii distribution is plotted in Fig. 4. The EHPSS dog segmentation contains only 21 vessels, of which 14 are downstream of the portal vein and within the liver. The EHPSS network has only nine terminal vessels (plus the shunt), and only 4 of these are downstream of a vessel that feeds the left lateral lobe (vessels 6, 7, 9, and 10).

These 4 vessels have an average length of 0.9 cm, and their preoperative and predicted postoperative radius distribution are plotted in Fig. 4.

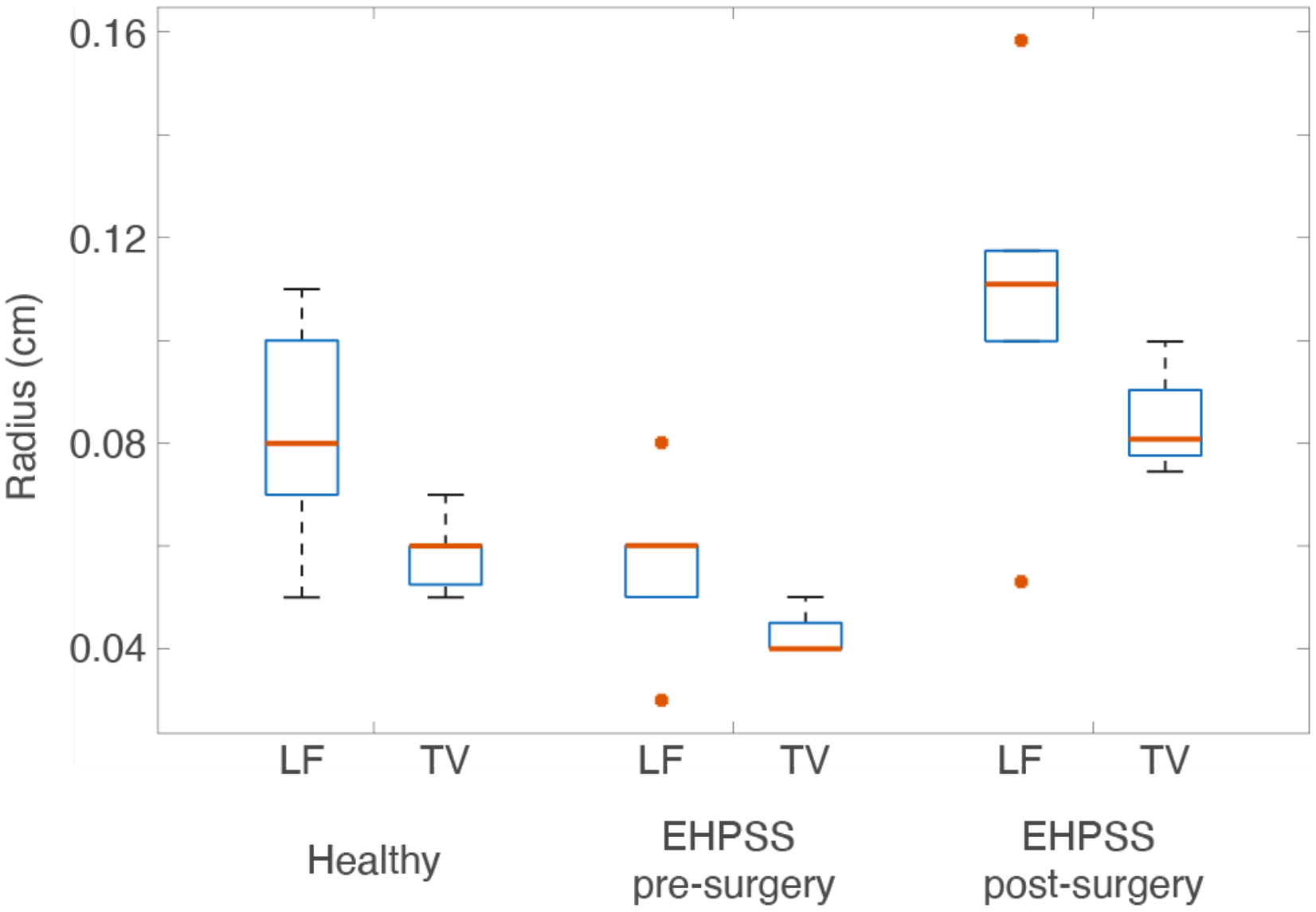

**Figure 1. Vessel radii distribution.** Radius distribution for major lobe-feeding branches (LF) and selected terminal vessels (TV) for the healthy, pre-surgery EHPSS, and predicted postoperative EHPSS portal networks.

The liver volume for each dog was extracted from the 3D renderings using the Segment Statistics module in 3D Slicer. The liver volume in the healthy dog is 154.8 mL, while in the EHPSS dog it is only 28.6 mL. The expected liver volume-to-weight ratio for healthy dogs with no hepatic disease is 22.1 mL/kg, with a 95% confidence interval of 12.9 – 31.3 mL/kg (Kinoshita et al., 2024). This range was found in dogs weighing 6.5 to 84.2 kg (Kinoshita et al., 2024). Another study reports a 95% confidence interval for the liver volume-to-weight ratio in healthy dogs with no history of hepatic disease of 14.3 – 34.7 mL/kg (Nishi et al., 2024). This range was found in dogs weighing from 2.2 to 104.3 kg (Nishi et al., 2024). The liver volume-to-weight ratio for the healthy dog in this study is 31.59 mL/kg, just above the upper range of Kinoshita’s results and within the range reported by Nishi. The EHPSS dog has a liver volume-to-weight ratio of 13.3 mL/kg, which is at the lower end of Kinoshita’s 95% confidence interval and below Nishi’s reported range.

**Table 2. Network dimensions for healthy and EHPSS dogs.**

| Healthy | | | | | EHPSS | | | | |
|---|---|---|---|---|---|---|---|---|---|
| Vessel | Label | Radius (cm) | Length (cm) | | Vessel | Label | Pre-G&R radius (cm) | Post-G&R radius (cm) | Length (cm) |
| 0 | PPV | 0.17 | 1.8 | | 0 | PPV | 0.2 | 0.2 | 0.4 |
| 1 | SV | 0.1 | 6.9 | | 1 | GDV | 0.09 | 0.09 | 1.0 |
| 2 | GDV | 0.1 | 5.7 | | 2 | SV | 0.15 | 0.15 | 1.7 |
| 3 | Term | 0.05 | 1.3 | | 3 | Term | 0.06 | 0.12 | 1.1 |
| 4 | Term | 0.05 | 2.5 | | 4 | Shunt | 0.22 | 0.004 | 9.5 |
| 5 | Term | 0.05 | 3.4 | | 5 | Term | 0.05 | 0.1 | 2.1 |
| 6 | Term | 0.06 | 0.6 | | 6 | Term | 0.04 | 0.08 | 1.5 |
| 7 | Term | 0.06 | 2.7 | | 7 | Term | 0.04 | 0.08 | 0.8 |
| 8 | Term | 0.06 | 1.6 | | 8 | Term | 0.06 | 0.11 | 0.8 |
| 9 | Term | 0.07 | 2.1 | | 9 | Term | 0.05 | 0.1 | 0.9 |
| 10 | Term | 0.06 | 1.9 | | 10 | Term | 0.04 | 0.07 | 0.4 |
| 11 | Term | 0.09 | 0.6 | | 11 | Term | 0.06 | 0.11 | 0.8 |
| 12 | Term | 0.06 | 0.9 | | 12 | Term | 0.03 | 0.05 | 0.8 |
| 13 | Term | 0.07 | 2.9 | | 13 | PV | 0.12 | 0.23 | 0.7 |
| 14 | | 0.07 | 1.2 | | 14 | | 0.11 | 0.35 | 1.7 |
| 15 | | 0.21 | 0.2 | | 15 | | 0.11 | 0.22 | 0.2 |
| 16 | | 0.11 | 0.7 | | 16 | | 0.07 | 0.14 | 1.2 |
| 17 | | 0.14 | 0.7 | | 17 | | 0.08 | 0.16 | 1.0 |
| 18 | | 0.07 | 0.8 | | 18 | | 0.19 | 0.16 | 1.3 |
| 19 | | 0.19 | 1.6 | | 19 | | 0.12 | 0.25 | 1.4 |
| 20 | | 0.22 | 1.3 | | 20 | | 0.16 | 0.32 | 1.1 |
| 21 | PV | 0.27 | 0.5 | | | | | | |
| 22 | | 0.2 | 3.0 | | | | | | |
| 23 | | 0.1 | 1.6 | | | | | | |

## Preoperative hemodynamics

Flow to the liver was held constant between the healthy and EHPSS networks, although in reality it may vary with the size and health of the dog. Enforcing the same inflow enables better comparisons of flow distribution between the networks and does not change how flow is distributed through the networks. Hemodynamic predictions are made in the preoperative EHPSS network (at week 0) and are shown in Fig. 5. Note that vessel 18, which connects the shunt to the rest of the portal network, exhibits negative flow, i.e., the flow entering via the PPV and SV is directed away from the liver towards the shunt. Because the network is a directed graph, negative flow indicates that flow through the vessel is reversed relative to the vessel orientation.

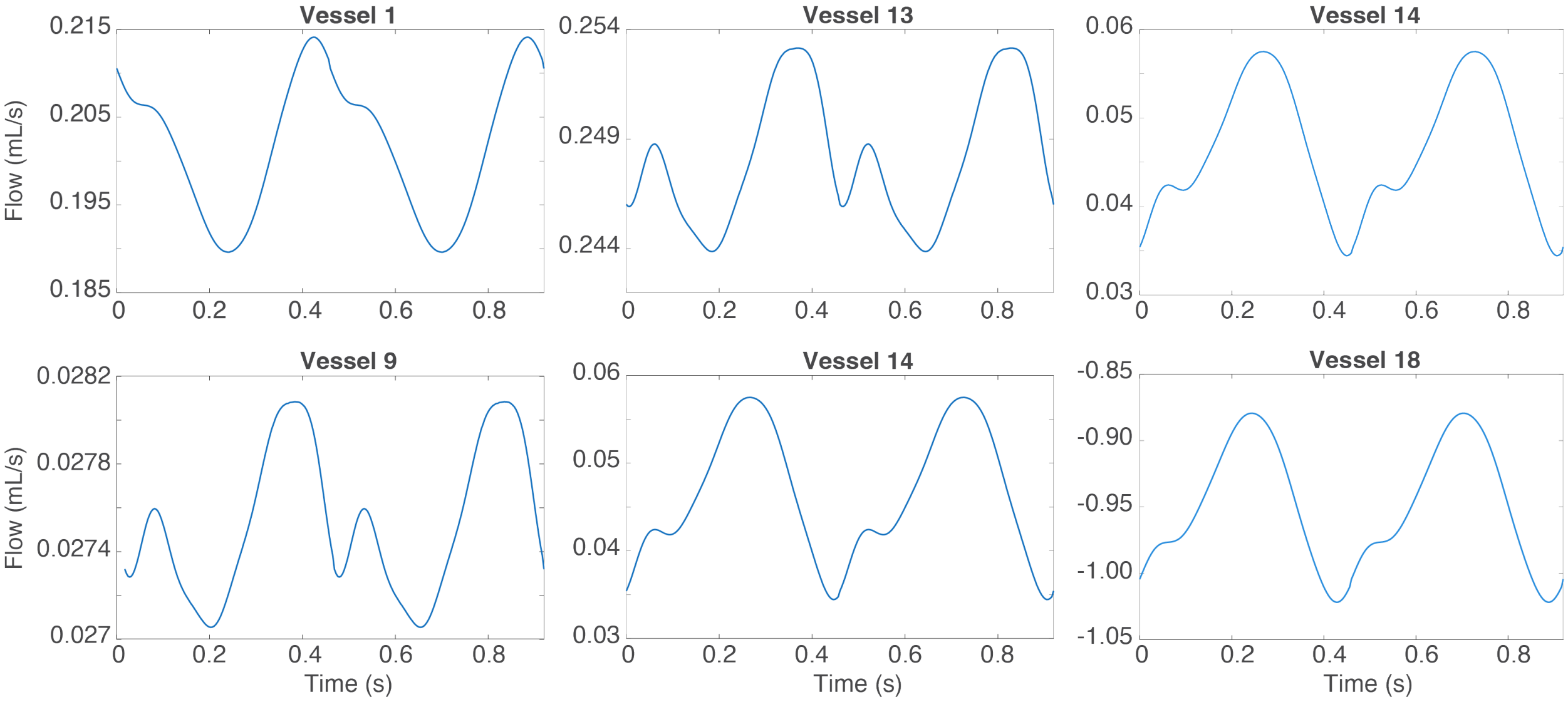

**Figure 2. Preoperative EHPSS blood flow.** Blood flow predictions over two cardiac cycles in six vessels of the original EHPSS network, i.e., at week 0.

Hemodynamic predictions for the healthy (Fig. 2a) and EHPSS (Fig. 2b) networks are shown in Fig. 6. Results for the healthy dog are plotted in black, and those for the EHPSS dog are plotted in orange and purple. Hemodynamic predictions are made in the portal vein and shunt of the preoperative EHPSS network. The figure shows the difference in blood flow to the liver (in week 0, pre-surgery) between the two dogs. In the healthy dog, 100% of the blood flow that enters the portal network travels through the liver. In the EHPSS, only 14% of blood flow entering the portal network travels through the liver. The other 86% passes through the shunt.

## Predicted postoperative hemodynamics

Fig. 6 shows the effect of instantaneous complete occlusion, simulated by removing the shunt from the network. All other network dimensions and connectivities were not altered. As expected, the flow to the liver was fully restored. However, pressure in this network jumped from the baseline values of 5.25-5.5 mmHg to 35-40 mmHg, indicating portal hypertension. This agrees with clinical findings, noting that the risk of portal hypertension is the primary reason EHPSS are not typically treated with complete surgical ligation (Swalec & Smeak, 1990; Beardall *et al.*, 2023).

To capture the effects of gradual shunt attenuation, we initiated slow-time shunt closure with simultaneous growth and remodeling of the portal vein network. Fig. 7 shows how the relative flow and radius change over the 4-week simulation, while Fig. 8 shows snapshots of hemodynamic predictions in the EHPSS network at 0, 1, 2, 3, and 4 weeks after remodeling is initiated. Predictions are shown for vessels 13, 4, 14, 18, and 9. These vessels were chosen to capture representative behavior throughout the network. Vessel 13 is the portal vein, which transports blood flow directly to the liver. Vessel 4 is the shunt. Vessel 14 feeds into the portal vein, delivering blood from the PPV and SV. Vessel 18 connects the shunt to the liver-spanning portal network. Finally, vessel 9 is an intrahepatic terminal vessel and represents the downstream vasculature within the liver.

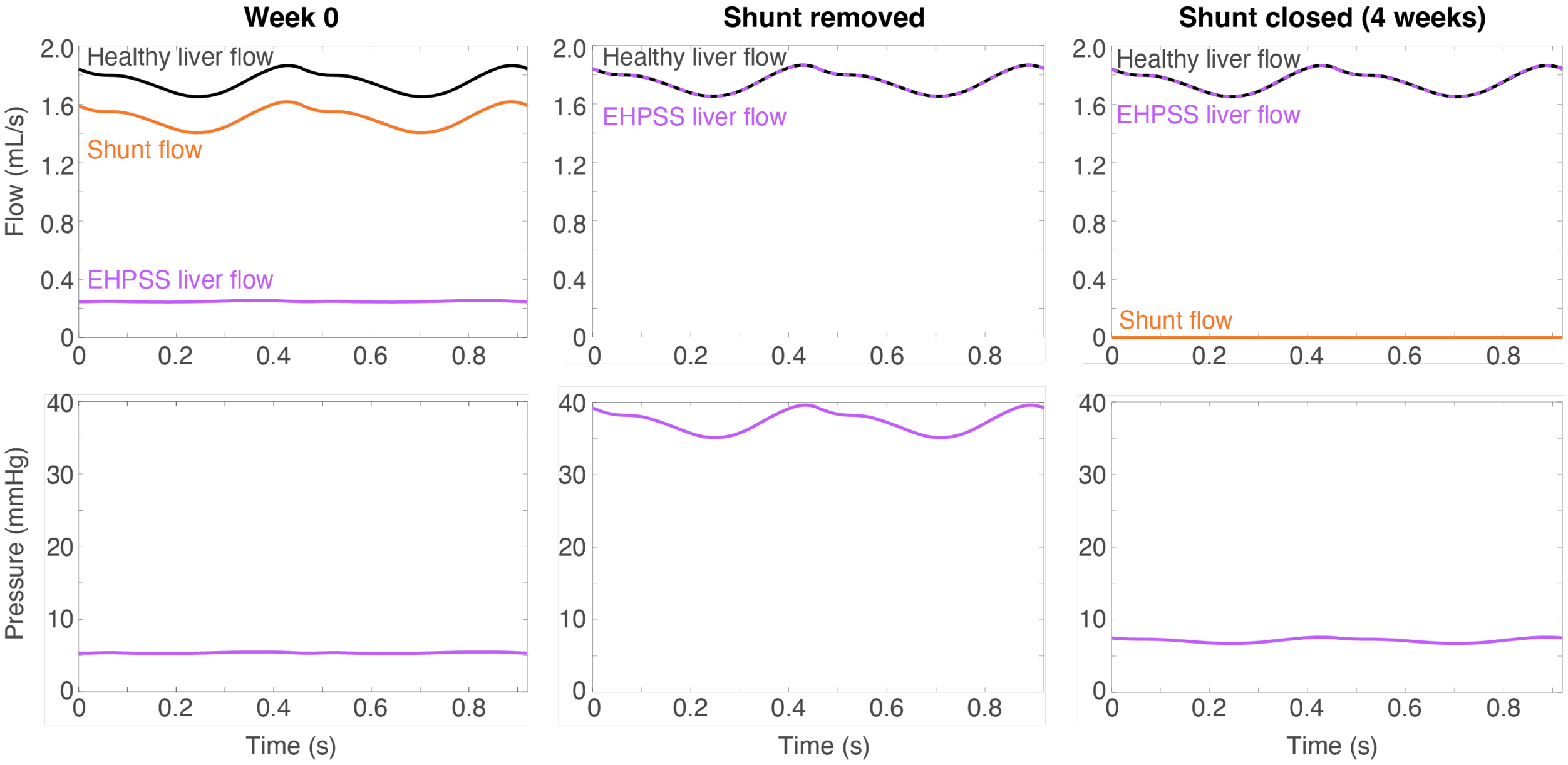

**Figure 3. Portal vein and shunt flow and pressure predictions.** Model predictions of flow and pressure at week 0 (before any network remodeling occurs), after instantaneous shunt removal, and after the shunt was gradually attenuated over four weeks. The black curves predict the healthy portal vein (vessel 18), the purple curves predict the EHPSS portal vein (vessel 13), and the orange curves predict the shunt in the EHPSS network (vessel 4).

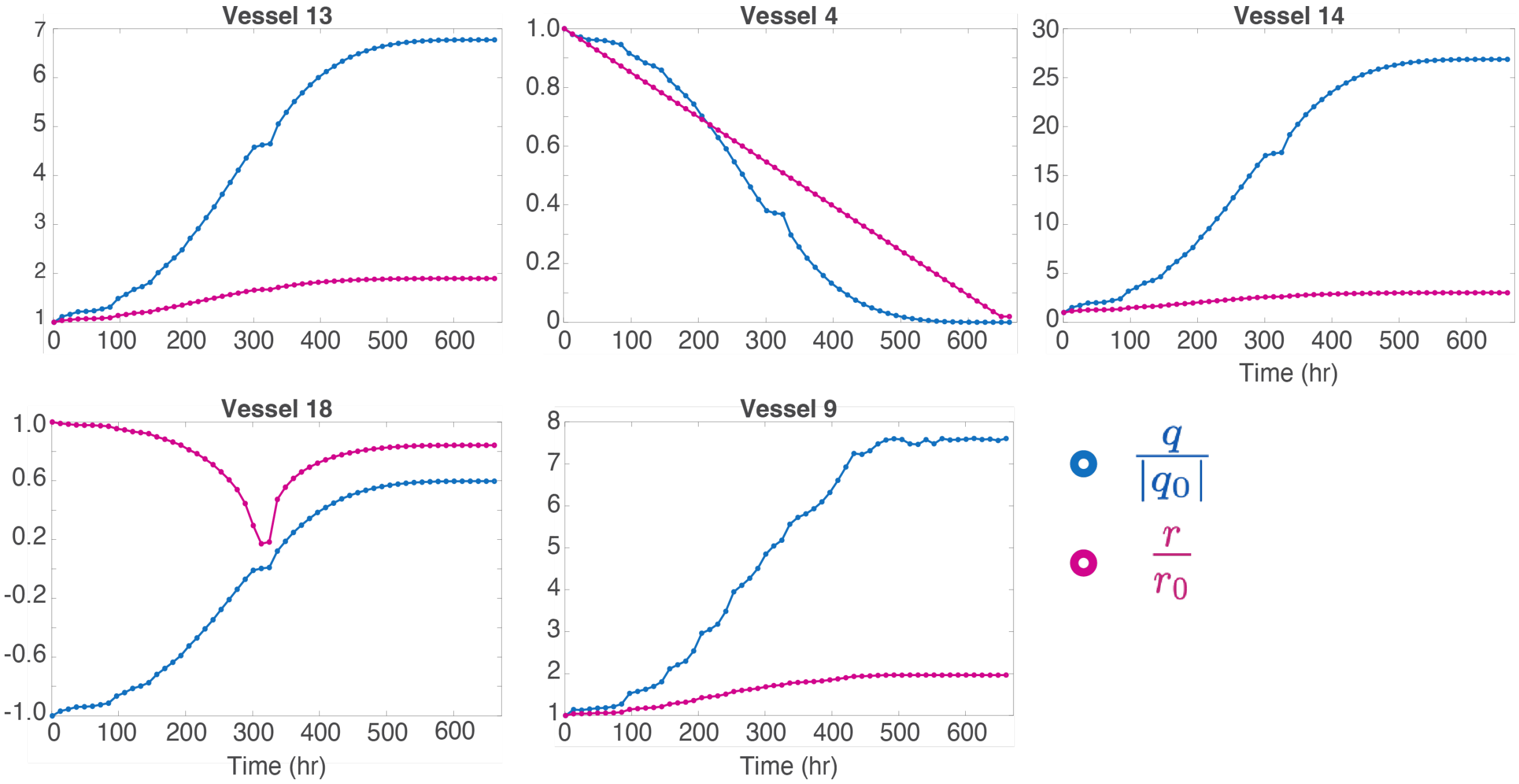

**Figure 4. Relative flow and pressure changes over four weeks.** Relative flow and radius in five vessels of the EHPSS network during the four weeks of network remodeling.

The shunt (Vessel 4) was closed linearly over the 4-week simulation (Fig. 7). In response, the flow through the shunt decreases monotonically, following a sigmoidal shape, with the largest changes in occurring between weeks 1 and 2 and weeks 2 and 3 (Fig. 8). At around 500 hours, the flow levels off close to zero (Fig. 7), and after 4 weeks, there is no flow through the shunt (Fig. 6). At this point, flow has been restored to the liver.

Flow through the portal vein (vessel 13) increases monotonically in a sigmoidal shape that mirrors the flow pattern of the shunt, with the largest increases between weeks 1-2 and weeks 2-3 (Fig. 8). Over the course of four weeks, the flow through the portal vein has a nearly 7-fold increase as blood flow is redirected through the liver. The portal vein’s growth over the four weeks of shunt closure also takes a sigmoidal shape, as it nearly doubles in radius to accommodate the increased blood flow as flow is redirected away from the shunt (Fig. 7). The pressure also increases as the shunt is closed and reaches its maximum at around 7.6 mmHg (Fig. 6 and 8). Note that while the pressure increases from the baseline by about 2 mmHg, it does not spike in a way indicative of portal hypertension as it does with instantaneous complete occlusion.

The intrahepatic terminal vessel (Vessel 9) exhibits similar changes in flow and radius to the portal vein. This is expected, as it is a direct descendant of the portal vein and there is no flow source between the portal vein and vessel 9. Like the portal vein, vessel 9 nearly doubles in radius to accommodate the 7- to 8-fold increase in flow. Because vessel 9 lies within the liver, the tissue it supplies will also see a 7- to 8-fold increase in blood flow.

Vessel 14 exhibits the most growth of any vessel in the network. It more than triples in size to accommodate the nearly 30-fold increase in flow (Fig. 7). In the original EHPSS network, the PPV contributes the most flow to the system because it has the largest cross-sectional area of the three inflow vessels. Most of that flow moves through vessel 18 towards the shunt. As the shunt closes and a smaller percentage of PPV blood flow goes towards it, that flow is redirected through vessel 14. Furthermore, the inflow from the SV, which originally went primarily through the shunt, is redirected through vessel 18 and then vessel 14 as the shunt narrows. So, while vessel 14 originally received very little flow from the PPV (only 2.7% of the total flow to the system), by the end of the 4-week simulation it receives all the flow from the PPV and SV, which amounts to 88.4% of the total flow to the system. Therefore, vessel 14 experiences the largest increase in flow and thus the most growth.

## Predicted flow reversal

Vessel 18 exhibits a different pattern from all other vessels because it undergoes flow reversal over 4 weeks. In the original EHPSS network, vessel 18 exhibits hepatofugal flow (flow directed away from the liver) (Fig. 6). As the shunt closes, the PPV flow to the shunt, and thus to vessel 18, is reduced. So, during the first couple of weeks, the blood volume in vessel 18 decreases, which in turn decreases the WSS and thus the radius. However, as the shunt continues to close, the flow from the splenic vein, which previously was directed entirely towards the shunt, begins to flow through vessel 18 and into the liver-spanning network. At this point, the blood volume in vessel 18 begins to increase, increasing the WSS and thus the radius. Therefore, the pattern of vessel shrinkage followed by growth seen in vessel 18 is characteristic of flow reversal in this model (Fig. 7).

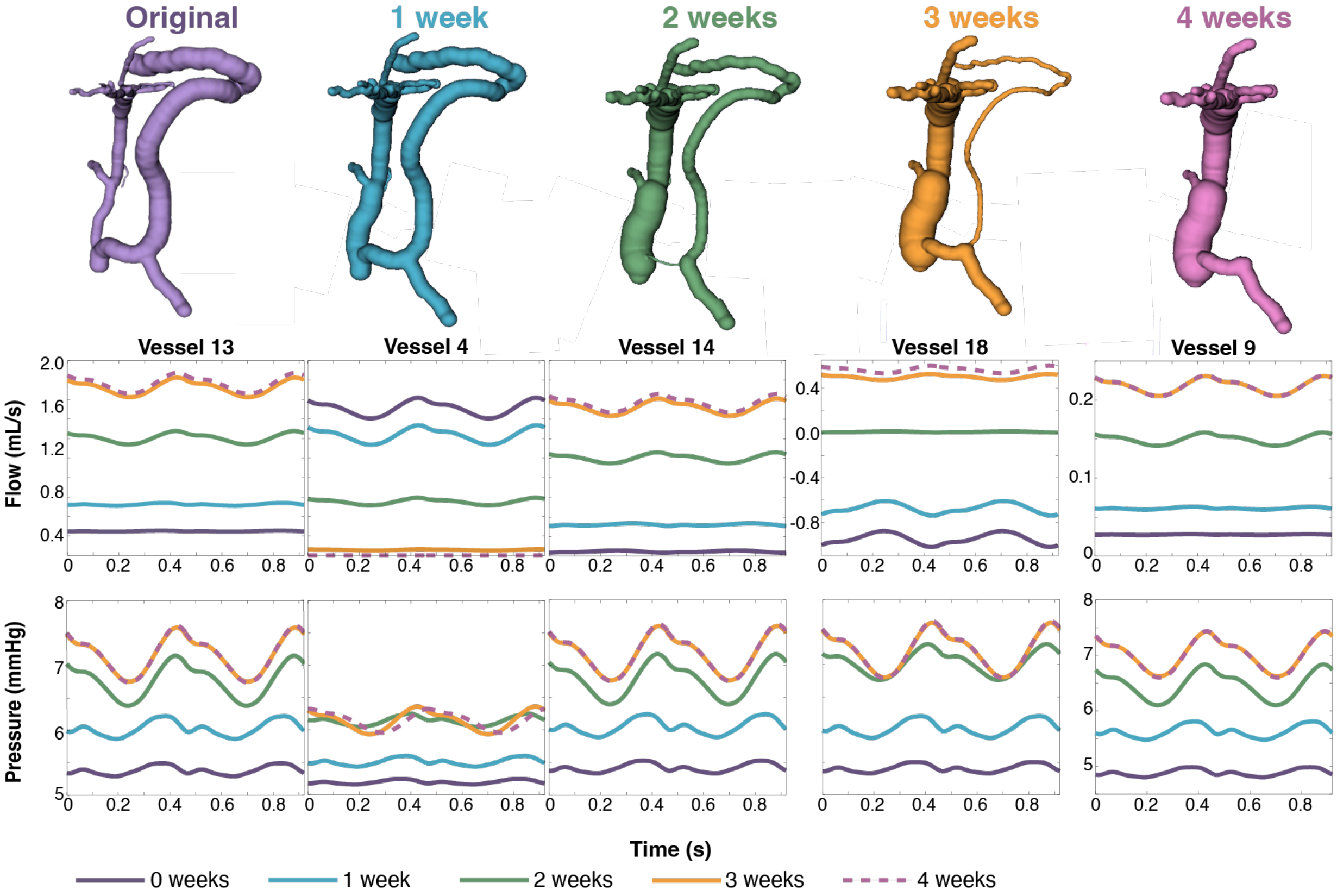

**Figure 5. Hemodynamic and geometric snapshots during the remodeling period.** 3D reconstructions of the EHPSS network at 0, 1, 2, 3, and 4 weeks after initiating network growth and remodeling. Predictions of flow and pressure in five different vessels of the EHPSS network at 0, 1, 2, 3, and 4 weeks after network remodeling was initiated.

The flow reversal indicated by the growth patterns of vessel 18 is shown in Fig. 8. Originally, vessel 18 had negative flow, meaning blood in this connector vessel flowed towards the shunt, away from the liver. After 4 weeks, the flow through vessel 18 has reversed, i.e., the flow is moving towards the liver. The point where the flow in vessel 18 crosses the $x$-axis and reverses occurs between the end of week 2 and the beginning of week 3, which is where the growth behavior changes in Fig. 7.

Network growth predictions at 0, 1, 2, 3, and 4 weeks after constrictor device placement are visualized in 3D reconstructions in Fig. 8. The shunt appears to have entirely disappeared after four weeks. In reality, it remains as a non-functional fibrous strip, but it can be eliminated from our model because it no longer transports blood.

# Discussion

This study develops the first patient-specific 1D CFD model guided by preoperative CTA images to examine hemodynamics in dogs with EHPSS. This congenital vascular anomaly is often found in small purebred dogs, including Yorkshire Terriers and Maltese (Nelson & Nelson, 2011). This condition is treated via shunt attenuation, but if not done using gradually closing constrictors, the dogs are at risk of portal hypertension (Vogt *et al.*, 1996; Beardall *et al.*, 2023). Our 1D CFD model includes gradual shunt attenuation and WSS-driven remodeling of the portal network. We examined hemodynamics in two dogs: a healthy dog and one with EHPSS. For each dog, we rendered the liver and portal vein networks from CTA images and solved our 1D CFD model to examine hemodynamics. We devised a growth model to predict postoperative hemodynamics. In the EHPSS dog, the pre-surgery model predicted substantial diversion of portal blood away from the liver before intervention (86% through the shunt), a marked increase in portal pressure after instantaneous complete occlusion (~35-40 mmHg), and a much smaller pressure rise when four-week shunt attenuation was coupled with vascular adaptation (maximum ~7.6 mmHg). These findings demonstrate the potential of the proposed framework to predict not only changes in portal hemodynamics under different shunt attenuation scenarios but also the associated vascular remodeling over time. With further validation, this approach could support patient-specific surgical planning by predicting hemodynamic and vascular adaptations to different shunt attenuation strategies and potentially help assess the risk of portal hypertension in individual patients.

## Anatomy and baseline hemodynamics

The EHPSS dog has a smaller liver and less developed intrahepatic portal vasculature than the healthy dog (Fig. 2 and 4, and Table 2), leading to a smaller portal network volume even when controlling for the size of the two dogs, consistent with clinical descriptions of EHPSS (D’Anjou *et al.*, 2004; Kummeling *et al.*, 2010; Sakamoto *et al.*, 2017; Umek *et al.*, 2023; Humphreys *et al.*, 2024; Kurihara *et al.*, 2024). However, the two datasets were obtained from different dogs. In addition to disease status, differences in age, body size, individual anatomy, and segmentation boundaries may contribute to differences in absolute vessel dimensions and network complexity.

The model captures key differences in hemodynamic patterns between the healthy and EHPSS portal networks. Most notably, the model predicts the hepatofugal flow that characterizes EHPSS (d’Anjou, 2007; White *et al.*, 2017; Łoszczyk & Wereżyński, 2026). In vessel 18, the model predicts negative flow, indicating flow away from the liver (Fig. 5 and 8). In the healthy network, the model predicts hepatopetal flow in all vessels. This indicates that the 1-dimensional geometry of this model is sufficient to make realistic predictions regarding the expected direction of blood flow in the EHPSS networks.

Predicting hemodynamics in the pre-surgery EHPSS network supports the hypothesis that blood is diverted away from the liver. While all blood flow in the portal network of a healthy dog passes through the liver, our model predicts that only 14% of total flow to the portal network passes through the liver in the dog with the left gastric phrenic shunt. The remaining flow travels through the shunt and bypasses the liver, indicating a shunt fraction (SF) of 86%. One study found that the average SF for dogs with congenital EHPSS was 84.02%, with a range of 22.37% to 94.07% (Daniel *et al.*, 1991), while a different study found that for dogs with left gastric-phrenic shunts, there was a mean SF of 27.8% and a range of 7.6% to 65.6% (Amaha *et al.*, 2019). The high predicted SF suggests that reduced delivery of portal-derived hepatotropic factors may have contributed to hepatic atrophy in this dog. This atrophy is seen in Fig. 2, where the liver is noticeably underdeveloped relative to a healthy liver. Using the formula developed by Kinoshita *et al.* (2024) to predict liver volume given dog weight, the EHPSS dog included would be expected to have a liver volume of 137.85 mL, indicating a -79.25% difference between predicted and actual liver volume. This is consistent with previous clinical observations, which indicated a range of -15.1% to -81.9% for dogs with EHPSS (Kurihara *et al.*, 2024).

Current standards for measuring EHPSS severity rely on clinical symptoms, biomarker levels, and imaging (Takeuchi *et al.*, 2025). Quantifying blood flow distribution between the liver and shunt with a 1D CFD model provides a new method to measure SF (Amaha *et al.*, 2019), which may be useful in clinical settings when determining treatment options. Furthermore, some clinicians hypothesize that liver size may indicate shunt severity, but predict that established computed tomography hepatic volumetry (CTHV) methods may overestimate liver volume in dogs weighing less than 6.5 kg (Kurihara *et al.*, 2024). The methods used in this study to measure liver volume with 3D volume renderings may address this issue. Other researchers have used imaging data to help determine treatment plans, which includes using intrahepatic portal vein branching grade to predict which dogs are good candidates for complete surgical ligation (Takeuchi *et al.*, 2025). The framework presented in this study may be valuable for predicting which dogs are good candidates for complete surgical ligation by virtually simulating the procedure and predicting changes in pressure and flow. Thus, the ability to predict blood flow within patient-specific networks expands access to precision medicine within veterinary health.

Beyond this work’s direct application to EHPSS dogs, the proposed framework is highly translational and has many potential applications to human medicine. For example, the human equivalent of EHPSS is known as Abernethy malformation (Baiges *et al.*, 2020). Although rare, diagnoses are on the rise due to improvements in imaging (El-Medany *et al.*, 2022), and this disease can cause many harmful symptoms, including abdominal pain, portopulmonary hypertension, and portosystemic encephalopathy (Department of Radiodiagnosis and Imaging, Fortis Escort Heart Institute, New Delhi, India *et al.*, 2022). In an observational study of Abernethy malformation, Baiges *et al.* (2020) found that about 17% of patients underwent surgical shunt closure. Thus, the modeling framework outlined in this study may also be viable as a surgical planning tool for human patients with abnormal portosystemic connections, despite being developed with canine data.

## Postoperative hemodynamics

This study aims to develop in silico surgical treatment plans for EHPSS. Our results demonstrate that instantaneous complete occlusion fully restores flow to the liver but is accompanied by a spike in pressure to nearly 40 mmHg, an approximately 8-fold increase from the dog’s baseline pressure (Fig. 6). A portal pressure of 40 mmHg puts this system well above the threshold for portal hypertension, indicated by portal pressure > 11-15 mmHg (Hogan *et al.*, 2010; Buob *et al.*, 2011). These simulations agree with clinical observations following acute shunt ligation (Vogt *et al.*, 1996; Beardall *et al.*, 2023), indicating that our 1D CFD model can be a viable clinical tool for predicting postoperative portal hypertension.

We also examined the predicted effects of gradual shunt attenuation, which is most commonly achieved with Ameroid constrictors or collophane banding, although technique selection varies among institutions (Serrano *et al.*, 2019; Konstantinidis *et al.*, 2023). After simulating shunt attenuation over four weeks, a timeframe that falls within clinically observed shunt closure times, our 1D CFD model restores flow to the liver without inducing pressure spikes indicative of portal hypertension (Fig. 6). Although predicted portal pressure increased by about 2 mmHg, the change was slight and remained below the threshold for diagnosing portal hypertension (Hogan *et al.*, 2010; Buob *et al.*, 2011). By allowing the portal vessels to grow in tandem with slow-time shunt closure, the model predicts that pressure remains in a physiologically healthy range, as is observed clinically (Vogt *et* *al.*, 1996; Worley & Holt, 2008). For example, Vogt *et al.* (1996) observed a 0-3 mmHg increase from resting portal pressure to Ameroid constrictor occlusion portal pressure. The 2 mmHg increase predicted by our model falls comfortably within this range.

## Postoperative vascular growth and remodeling

Predicted vasculature growth and remodeling provide insights into patterns of blood vessel adaptation in postoperative EHPSS dogs. In isolated vessels governed by Poiseuille’s law (Pfitzner, 1976), flow is proportional to the fourth power of the radius. This power-law behavior is clearly visible in the shunt during weeks 2-4 post-operation (Fig. 7). However, because the vessels are embedded within a network, flow in a single vessel is also impacted by pressure distributions within the network (Pries & Secomb, 2025). The observation that the flow in the shunt is sustained after the first week despite the decreasing radius suggests that the pressure gradient across the shunt increases as the shunt initially closes. Therefore, in the initial stages following shunt closure, hemodynamic changes, network growth, and network remodeling are driven primarily by changes in the pressure gradient across the network. After approximately one week, shunt resistance increases rapidly at a rate inversely proportional to the fourth power of its radius, while its pressure increases more slowly. Changes in resistance begin to overpower the changes in pressure, and shunt resistance dominates the flow calculations. Thus, flow during this stage is predicted to be rapidly diverted from the shunt and redirected to the portal network.

The geometric changes (i.e., shunt attenuation) are used to induce hemodynamic changes in the shunt. However, in the rest of the network, we use the subsequent hemodynamic effects of shunt attenuation to inform geometric changes (i.e., vessel growth). Because we used WSS as a proxy for flow to inform how hemodynamics regulates network growth, the flow through these vessels is proportional to the third power of the radius, rather than the fourth (Equation (11)). For example, the radius of vessel 9 nearly doubles while its flow increases nearly 8-fold ($2^3 = 8$) (Fig. 7). Thus, the model uses the increased flow through the network induced by shunt attenuation to grow the network, assuming that WSS remains constant over time. Previous clinical studies have measured portal vein radius and shunt fraction in dogs with EHPSS at a few discrete time points, typically before surgery and several months after surgery (Vogt *et al.*, 1996; Park & Yoon, 2019; Park *et al.*, 2022). The model presented in this study offers a new method to predict growth patterns between these discrete measurements.

After simulating gradual shunt attenuation, most vessels in the portal network doubled in radius, while vessel 14 nearly tripled. This result falls within the expected range of 2- to 20-fold enlargement of collateral vessels after adjacent large-vessel occlusion (Persson & Buschmann, 2011), indicating that the model realistically represents flow-induced vascular remodeling. Our results also agree with findings from a case study by Park & Yoon (2019) examining remodeling in one dog that underwent EHPSS closure with cellophane banding; they reported that the portal vein grew to 1.75 times its original radius after forty days and 1.95 times its original radius after six months. This aligns with our model predictions of portal vein growth, which also predicted that the radius would nearly double in the final configuration. A second case study in a dog that underwent EHPSS surgery with cellophane banding (Park *et al.,* 2022) found that the portal vein was 1.7 times its original radius three months post-operation. In this study, the vessel only grew to 1.77 times its original radius fourteen months post-operation. In the same case study, the dog started with a Pv:Ao of 0.42, which increased to 0.72 at 3 months post-operation and 0.75 fourteen months post-operation. The model presented in the current study predicted a change in Pv:Ao from 0.46 to 0.88 (a 91% increase), similar to the Park *et al.* (2022) case study, which reported a 79% increase in Pv:Ao from the original to the final network configurations.

Table 2 lists the predicted growth of all postoperative EHPSS vessels. Fig. 4 compares measured and predicted radii of lobe-feeding vessels and terminal vessels, showing that the predicted radii of the postoperative EHPSS network increased relative to the preoperative network. Because the structured trees, which serve as the outflow boundary conditions, bifurcate until the vessels are smaller than a fixed minimum radius, the structured trees for the postoperative EHPSS network have more vessels than those for the preoperative EHPSS network. This feature mimics the angiogenesis observed in postoperative EHPSS dogs (Tivers *et al.*, 2014). Fig. 4 also shows that the mean radii in the predicted postoperative EHPSS network exceeded the observed radii in the healthy network. This may indicate that this model’s predictions overshot the dimensions of a recovered postoperative network. However, if we scale to the ratio of Pv:Ao between the healthy and EHPSS dogs as

$$r_{EHPSS} = r_{healthy} \frac{Pv:Ao_{EHPSS}}{Pv:Ao_{healthy}},$$

which states that the ratio of portal network radii and Pv:Ao should be the same across individuals, the mean radius of the pre-surgery EHPSS network is 0.072 cm (using the observed Pv:Ao for both dogs and the healthy radii documented in Table 2). Using the same equation and the model-predicted Pv:Ao of the postoperative EHPSS dog (0.88), the mean radius of the predicted postoperative EHPSS portal network is 0.137 cm. We observed a mean radius of 0.0976 cm in the pre-surgery EHPSS dog, and the 1D CFD model predicted a postoperative mean radius of 0.147 cm (Table 2), similar to those predicted by the scaling equation. These results are consistent with previous case studies that have observed near doubling of the portal vein radius after gradual attenuation (Park & Yoon, 2019; Park *et al.*, 2022). Taken together, this suggests that the apparent overshooting of healthy radii by the growth and remodeling model could be due to differences in individual anatomy.

In summary, our study shows that the proposed modeling framework can make physiologically realistic, long-term growth predictions in a purely 1-dimensional geometry. The model successfully predicts flow direction and shunt fraction, a realistic postoperative Pv:Ao, realistic portal pressure under two different shunt closure regimes, and realistic postoperative blood flow distribution. Thus, the results of this study indicate that we can successfully use an entirely 1-dimensional CFD model to predict slow-time, blood flow-induced vascular remodeling. To the best of our knowledge, this is the first study to do so.

## Limitations

The primary limitation of this study is its exemplary nature; we only examined hemodynamics in two dogs. However, our primary objective was to devise a computational methodology to study EHPSS, and we successfully established a pipeline to do so. In this pipeline, predictions are restricted to the vessels visible in the CTA images. Smaller, downstream vessels below image resolution cannot be directly included in the model and are instead represented by structured trees. For this study, we had only archival data for the included dogs. As a result, we inferred many parameters, including inflow waveform, cardiac cycle length, and pressure values from the literature. To address this limitation, we recently obtained IACUC approval to recruit new patients (dogs). This will enable us to build a database of patient-specific parameters and validate the model’s results for each patient. We plan to bring the recruited dogs back for imaging 3-6 months post-operation, allowing us to generate longitudinal data on vasculature and liver growth and remodeling to validate this portion of the model. We also plan to implement stenosis as a method of modeling shunt closure, rather than assuming the entire shunt radius will decrease, in future model iterations, which will more accurately capture the physiology of gradual shunt attenuation.

Another limitation is the simplified assumption that the vasculature will self-regulate to maintain constant WSS. In reality, mechanical stresses beyond WSS can induce vascular remodeling, including circumferential and axial wall stress (Pries *et al.*, 2005; Humphrey, 2008). The vasculature self-regulates to maintain homeostasis of these mechanical stresses in addition to maintaining a homeostatic WSS. Our model produced realistic predictions using solely WSS; future iterations should investigate whether incorporating regulation of circumferential and axial wall stress improves predictions of hemodynamically driven growth and remodeling, or whether adding these stresses increases model complexity without meaningfully improving results. We anticipate that incorporating these other mechanisms may help ensure that the model radius predictions do not overshoot the true values.

Finally, the current study does not account for how the hepatic artery network affects the local liver environment. Dogs with EHPSS often have a larger hepatic artery-to-aorta ratio than healthy dogs (Humphreys *et al.*, 2024). This phenomenon may indicate a canine hepatic arterial buffer response that compensates for decreases in portal flow due to shunting or occlusion. After shunt closure, this study observed that the hepatic artery returned to a normal size. Including these effects in a future iteration of the model may provide a more realistic representation of how total blood flow to the liver differs between healthy and EHPSS dogs.

## Conclusion

This study develops the first computational framework for studying postoperative recovery after canine portosystemic shunt closure. The combined hemodynamic and geometric impact of shunt closure is captured by the novel coupling of a vascular growth and remodeling model driven by an imposed mechanical insult (a surgically implanted Ameroid constrictor or cellophane band) in a 1D CFD model solved on portal vein networks extracted from CTA images. This model occludes the shunt for 28 days and captures hemodynamics across the entire network at each hour during shunt occlusion. The current model predicts hemodynamics in all vessels extracted from the CTA image but can be expanded to a larger organ-spanning network, making it preferable for clinical applications. Thus, this is the first 1D CFD model that can simulate changes in both hemodynamics and network growth in downstream organ vascular networks as an upstream vessel is gradually occluded. We developed our model to study dogs with EHPSS, but the framework is highly translational. It could apply to any cardiovascular disease characterized by slow-time vessel occlusion accompanied by simultaneous local vascular adaptation.

# Additional Information

## Data availability statement

Code and volume renderings used for this project are available at https://github.com/schuylerbrennan/ehpss-shunt-closure. DICOMs can be made available upon request.

## Competing interests

The authors report no competing interests.

## CRediT authorship contribution statement

**Schuyler Brennan** – Conceptualization, Methodology, Software, Validation, Formal Analysis, Investigation, Writing – original draft, Writing – review & editing, visualization, Funding acquisition. **Nate Nelson** – Conceptualization, Validation, Resources, Writing – Review & Editing, Supervision, Funding acquisition. **Sohee Bae** – Validation, Resources, Writing – Review & Editing. **Mette Olufsen** –

Conceptualization, Methodology, Validation, Writing – Review & Editing, Visualization, Supervision, Funding acquisition.

## Funding

This work was supported by the NSF-RTG Modeling and Uncertainty Quantification for Life Sciences Award #2342344, NSF GRFP Award #DGE-2631997, NC State’s Comparative Medicine Institute, and the NC State Genetics and Genomics Scholars program.

## Acknowledgments

The authors wish to thank Dr. Mitchel Colebank for his feedback during model development and Jennifer Bishop for her administrative assistance and expertise.

## Generative AI Statement

Generative AI was not used to prepare this manuscript.